\documentclass[aps,prl,reprint,superscriptaddress,floatfix,longbibliography]{revtex4-2}

\usepackage{amsmath, amssymb, bm, bbold}
\usepackage{graphicx}
\usepackage{xcolor}
\usepackage[normalem]{ulem}
\usepackage{hyperref}
\hypersetup{colorlinks=true, linkcolor=blue, urlcolor=cyan, citecolor=blue}

\begin{document}

\title{Reading out topology from an infinitely hot chain}

\author{C\u{a}t\u{a}lin Pa\c{s}cu Moca}
\email{mocap@uoradea.ro}
\affiliation{Department of Physics, University of Oradea, 410087 Oradea, Romania}
\affiliation{Department of Theoretical Physics, Institute of Physics, Budapest University of Technology and Economics, H-1111 Budapest, Hungary}
\affiliation{MTA-BME Lend\"ulet ``Momentum'' Open Quantum Systems Research Group, Budapest University of Technology and Economics, H-1111 Budapest, Hungary}
\author{Bogdan Ostahie}
\affiliation{National Institute of Materials Physics, 077125 Bucharest-Magurele, Romania}
\author{Bal\'azs D\'ora}
\affiliation{Department of Theoretical Physics, Institute of Physics, Budapest University of Technology and Economics, H-1111 Budapest, Hungary}
\affiliation{MTA-BME Lend\"ulet ``Momentum'' Open Quantum Systems Research Group, Budapest University of Technology and Economics, H-1111 Budapest, Hungary}

\date{\today}

\begin{abstract}
At infinite temperature a many-body system has no structure left, and ground-state signatures of topology are gone. We show that one local measurement brings topology back. 
A particle found on one site of an infinitely hot Su--Schrieffer--Heeger chain carries the winding number in its later motion: for free fermions its chiral displacement averages exactly 
to half the winding number, and, injected at the chain end, it stays bound to the edge only in the topological phase. 
With nearest-neighbour interactions, tensor-network simulations show that the bulk signal remains remarkably robust up to $V\approx 2J$, 
although it is no longer quantized, while the edge memory persists for long times at weak coupling. We implement the protocol as a Floquet 
circuit of two-qubit gates, initialized from random bitstrings and requiring no state preparation. On a 16-qubit IBM quantum processor, we 
observe the bulk and edge signatures of the SSH topology, both with and without interactions. Beyond the static limit, increasing the Floquet
 time step drives the circuit into anomalous Floquet phases supporting both zero- and $\pi$-quasienergy edge modes. By measuring the chiral 
displacement for two different orderings of the gate layers, we resolve the winding numbers of both quasienergy gaps and experimentally distinguish phases that have no static counterpart.
\end{abstract}

\maketitle

\emph{Introduction.---}Topological phases are identified through the ground state: Berry phases, quantized responses and protected boundary modes~\cite{Su1979,Ryu2002,Delplace2011,asboth.2016,Xiao.2010,Atala.2013,pollmann2010entanglement}.
At infinite temperature every many-body state is equally likely, the density matrix is proportional to the identity, and all these signatures vanish~\cite{Stolze_1992,Vidmar_2021,moca_2025}.
The Hamiltonian that drives the dynamics still has a definite band topology, however. Can this information be extracted from the \emph{dynamics} 
of a state with no structure at all~\cite{kemp2017long,Viyuela2014a,Viyuela2014b,Bardyn.2018,Budich2015,huang2014topological,viyuela2018observation}?

For non-interacting particles, topology can be read out dynamically from a structured initial state. The displacement of a localized wave packet weighted by its sublattice, the mean chiral displacement (MCD), converges to $\nu$, the winding number~\cite{mondragon2014topological,Cardano.2017,maffei2018topological,meier2018observation,Xu.2018,kitagawa2012observation,Ostahie.2023,derrico2020bulk}, and it has been measured with photons and cold atoms~\cite{Cardano.2017,meier2018observation,Xu.2018}. For a periodically driven (Floquet) walk, read out for the two cyclic orderings of the drive, it gives the winding numbers of both quasienergy gaps, at $0$ and at $\pi$~\cite{asboth2014chiral}, which reaches the anomalous Floquet phases that have no static counterpart~\cite{kitagawa2010exploring,asboth2013bulk}.
Here we ask what remains of this idea in a hot, interacting many-body system, and whether it can be turned into an experiment that needs no state preparation at all.

Our answer has four parts. (i) After one site of an infinitely hot chain is measured and found occupied, the extra particle performs a chiral walk on an invariant background: its MCD is $\nu/2$, and its return probability to the chain end gives the weight of the topological end mode. This contrast is exact only at infinite temperature. (ii) The signal survives interactions: for nearest-neighbour interactions up to about $1.6$--$2J$ the bulk signal is almost unchanged, although no longer quantized, and the edge memory lives longer the more the interaction lies below the gap.
(iii) The protocol maps onto a Floquet circuit of two-qubit gates that starts from random bitstrings. On $16$ qubits of \texttt{ibm\_kingston} we observe the difference between topological and trivial chains in the bulk and edge signals, with and without interactions, consistent with tensor-network simulations of the same circuit. (iv) At a larger time step the circuit realizes anomalous Floquet phases, with end modes at quasienergy $\pi$ 
as well as at zero. Read out for the two orderings of the gate layers, the same chiral displacement probes the winding numbers of both gaps, and we test this on the quantum processor. 
 Without interactions the protocol represents a single-particle quantum walk~\cite{Cardano.2017,meier2018observation,Xu.2018}; the new ingredient comes from the infinitely hot ensemble, which removes the need of state preparation. 

Earlier studies of topological chains on quantum processors prepared pure states~\cite{smith2022crossing,chang2025probing}. Averages over random product states, or over typical random states, have been used on quantum simulators to measure infinite-temperature spin transport~\cite{joshi2022observing,rosenberg2024dynamics,richter2021simulating,keenan2023evidence} and the edge spins of topological chains~\cite{mi2022noise,zhang2022digital,dumitrescu2022dynamical}, so that topology was seen only at the boundary.

\begin{figure}[t]
\includegraphics[width=\columnwidth]{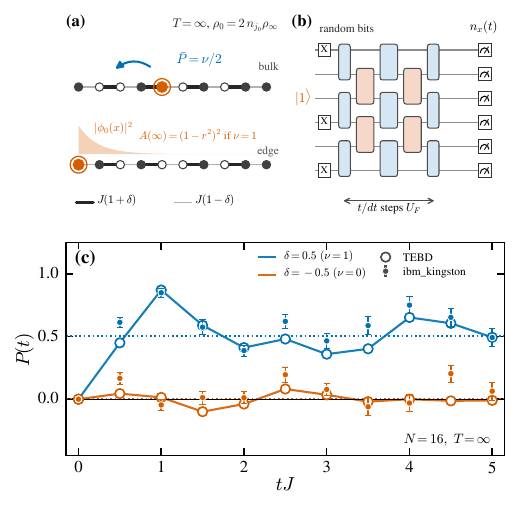}
\caption{Protocol and main result. (a) An open SSH chain at infinite temperature: every site is occupied (filled) or empty (open) at random. One site $j_0$ is measured and found occupied (orange), which leaves the state $\rho_0=2n_{j_0}\rho_\infty$. Thick and thin bonds are the hoppings $J(1+\delta)$ and $J(1-\delta)$. Top: injection in the bulk; the particle drifts towards one side of its unit cell and its chiral displacement averages to $\nu/2$. Bottom: injection at the chain end; in the topological phase part of the particle stays in the end mode $\phi_0$ (shaded envelope), so that $A(\infty)=(1-r^2)^2$. (b) The same protocol on a quantum processor: a random bitstring with qubit $j_0$ set to $|1\rangle$ is prepared with $X$ gates, evolved by $t/dt$ steps of the Floquet operator $U_F=e^{-ih_Adt/2}e^{-ih_Bdt}e^{-ih_Adt/2}$ built from number-conserving two-qubit gates on the bonds of type A [$J(1-\delta)$, blue] and B [$J(1+\delta)$, orange] (the terms of $h_A$ and $h_B$ defined below), and all qubits are measured. The average over all bitstrings with qubit $j_0$ set to one reproduces $\rho_0$ exactly; the experiment uses a random sample. (c) Chiral displacement $P(t)$ measured on 16 qubits of \texttt{ibm\_kingston} ($V=0$, post-selected on the particle number; error bars: standard error over 144 random bitstrings) for a topological ($\delta=0.5$, blue) and a trivial ($\delta=-0.5$, orange) chain. Lines: exact Floquet evolution; open circles: TEBD of the circuit, at every Floquet step; dotted lines: time averages $\bar P$.}
\label{fig:sketch}
\end{figure}

\emph{Model and protocol.---}We consider spinless fermions on an open chain of $N$ sites,
\begin{multline}
H=\sum_{j=1}^{N-1}J\left[1+(-1)^{j}\delta\right]\left(c_j^\dagger c_{j+1}+\text{h.c.}\right)\\
+V\sum_{j}\left(n_j-\tfrac12\right)\left(n_{j+1}-\tfrac12\right),
\label{eq:H}
\end{multline}
with $\hbar=J=1$. The odd bonds $(1,2),(3,4),\dots$ carry the hopping $1-\delta$, the others $1+\delta$. We call the odd bonds type A and the even bonds type B, and write $H=h_A+h_B$, where $h_A$ ($h_B$) collects the hopping and the interaction terms of the bonds of type A (B); the terms within each of them commute. At $V=0$ the same symbols denote single-particle matrices: $h=h_A+h_B$ with $h_{j,j+1}=h_{j+1,j}=J[1+(-1)^j\delta]$, so that $H=\sum_{jk}h_{jk}\,c_j^\dagger c_k$. Without interaction the bands have edges at $\pm2\delta$. For $\delta>0$ the chain ends on a weak bond and has a zero mode $\phi_0$ at site 1, with amplitudes $(-r)^n$ on the odd sites, $r=(1-\delta)/(1+\delta)$, and weight $|\phi_0(1)|^2=1-r^2$ on the first site; the winding number is $\nu=1$. For $\delta<0$ the chain is trivial, $\nu=0$.
Under the Jordan--Wigner mapping, $H$ is an XXZ chain with alternating XY couplings, which is native to qubit hardware.

The initial state is $\rho_\infty\propto\mathbb 1$. One site $j_0$ is measured and found occupied, which leaves $\rho_0=2n_{j_0}\rho_\infty$, the featureless background with one extra particle. Equivalently, the excess density $N_x(t)-\tfrac12=2\langle\delta n_{j_0}(0)\,\delta n_x(t)\rangle_\infty$, with $\delta n=n-\tfrac12$, is an infinite-temperature correlator  of the same type as the spin-transport correlators measured on a superconducting processor~\cite{rosenberg2024dynamics} and with a quantum-gas microscope~\cite{wei2022quantum}.
We use two readouts. In the bulk, the chiral displacement
\begin{equation}
P(t)=\sum_x(-1)^{x+1}\big[\ell_{c(x)}-\ell_{c(j_0)}\big]\big(N_x(t)-\tfrac12\big),
\label{eq:P}
\end{equation}
where $\ell_c$ is the position of the unit cell and the sign selects the sublattice. At the edge ($j_0=1$), the memory function
\begin{equation}
A(t)=2\big[N_1(t)-\tfrac12\big]\label{eq:A},
\end{equation} 
which needs no choice of unit cell.

\begin{figure}[t]
\includegraphics[width=\columnwidth]{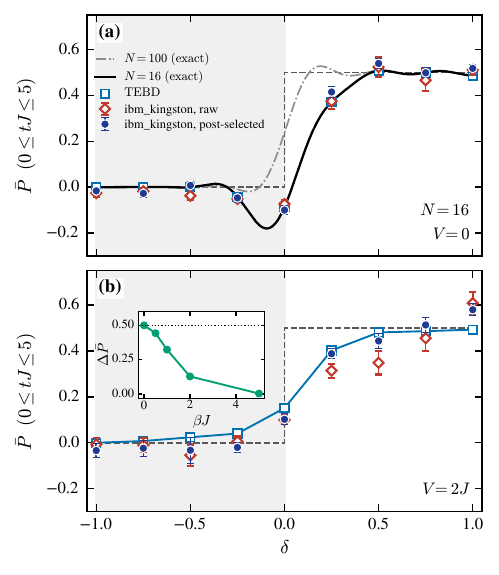}
\caption{Bulk readout on 16 qubits. Time-averaged chiral displacement $\bar P$ over $0\le tJ\le5$ against the dimerization $\delta$ (injection at the centre, Floquet circuit with $dt=0.5$). (a) $V=0$: exact Floquet evolution for $N=16$ (solid) and $N=100$ (dash-dotted), tensor-network simulation (TEBD) of the same circuit (squares), and hardware data from \texttt{ibm\_kingston}, raw (open diamonds) and post-selected on the particle number (filled circles). Dashed: $\nu/2$; shaded: trivial phase. (b) The same at $V=2J$. Hardware error bars: standard error over 144 random bitstrings (64 at $V=2J$, $\delta\le-0.75$); calibration drift is not included. Inset of (b): contrast $\Delta\bar P$ between the topological and the trivial chain ($|\delta|=0.5$, free chain, long-time average) against inverse temperature; the contrast is largest at infinite temperature.}
\label{fig:hw}
\end{figure}

\emph{Why the infinite-temperature state is the best.---}Because $\rho_\infty$ commutes with every Hamiltonian, the 
background never changes. At $V=0$ the only dynamics is that of the injected particle, $N_x(t)-\tfrac12=\tfrac12|U_{xj_0}(t)|^2$ with $U=e^{-iht}$ the single-particle propagator. Starting from a single site, the particle populates all bands 
with equal weight, 
and the sum over all of them yields $\bar P=\nu/2$, the single-particle MCD~\cite{Cardano.2017,maffei2018topological}. The 
many-body ensemble only supplies a background that drops out, so at $V=0$ the protocol is a single-particle quantum 
walk; the many-body content begins at $V\neq0$. Its return probability to site 1 is set by the end mode alone: the bulk 
modes dephase and $A(\infty)=|\phi_0(1)|^4=(1-r^2)^2$ in the topological phase ($0.79$ at $\delta=0.5$), zero in the 
trivial one.
For an initial thermal state the occupation of the bands is no longer uniform and the quantization is lost: the contrast $\Delta\bar P=\bar P_{\rm top}-\bar P_{\rm triv}\approx 0.50$ at $|\delta|=0.5$ and  $\beta J=0$, and 
decreases towards zero as the temperature is lowered [inset of Fig.~\ref{fig:hw}(b)]. Thus,  the featureless state, which 
looks like the worst case for topology, is the best case for this readout.

\emph{Floquet circuit.---}On a quantum processor the evolution is a sequence of steps $U_F=e^{-ih_Adt/2}e^{-ih_Bdt}e^{-ih_Adt/2}$, where $h_A$ and $h_B$ are the operators of the two bond types defined after Eq.~\eqref{eq:H}, each a sum of commuting two-site terms, so that $e^{-ih_A\tau}$ and $e^{-ih_B\tau}$ are layers of two-qubit gates [Fig.~\ref{fig:sketch}(b)]. We use $dt=0.5$ and up to ten steps.
We do not treat $U_F$ as an approximation of $e^{-iHt}$~\cite{childs2021theory} but as a Floquet chiral walk in its own right~\cite{kitagawa2010exploring,asboth2013bulk,Cardano.2017}. Its MCD measures the Floquet winding numbers of the $0$ and $\pi$ quasienergy gaps~\cite{asboth2013bulk,Cardano.2017}. Here the single-particle quasienergies are confined to $|\varepsilon|dt\le\|h_A\|dt+\|h_B\|dt=2Jdt=1<\pi$, so the $\pi$ gap never closes and the walk has the same winding number as $H$~\footnote{A larger step, $J\,dt=2$, lies beyond the first gap closing at $J\,dt=\pi/2$ and probes both the $0$ and the $\pi$ modes; we address this limit in Supplemental Material~\cite{SM}}.
A Floquet drive normally heats an interacting system towards infinite temperature~\cite{dalessio2014long,lazarides2014equilibrium}, which is the main obstacle for interacting Floquet topology. 
Here the evolution starts at infinite temperature, so heating cannot erase the signal.
Averaging over all $2^{N-1}$ bitstrings with bit $j_0$ set to one reproduces $\rho_0$ exactly (the experiment samples a random subset, see below); every bitstring needs only $X$ gates.

\emph{Topology on a quantum processor.---}We ran the circuit on 16 qubits of \texttt{ibm\_kingston}, injecting the 
particle at the centre and averaging over random bitstrings. The signal is half a particle on top of a background of 
eight, so we add the measured deviation from the exact result to the exact bitstring average. The reported value is 
therefore the exact bitstring average plus a measured noise correction [Eq.~\eqref{eq:Sest} of the Supplemental Material], 
not a direct average of raw bitstrings. We have not measured how many bitstrings a direct average would need, nor how this 
number scales with $N$, and the post-selected fraction of shots will fall with the number of qubits (about one half 
survive at 16 qubits). The only error mitigation is to discard shots that violate particle-number conservation~\cite{endo2018practical,bonetmonroig2018low}. Sixteen sites are already enough: away from the transition the exact time 
averages for $N=16$ and $N=100$ coincide [Fig.~\ref{fig:hw}(a)] (see also~\cite{SM}).

The measured chiral displacement follows the exact walk in time and averages to $\nu/2$ in the topological chain and to 
zero in the trivial one [Fig.~\ref{fig:sketch}(c)]. 
Scanning $\delta$, the hardware reproduces the exact 16-site curve of the time average to within a few hundredths, far 
below the step height $1/2$ [Fig.~\ref{fig:hw}(a)]. That curve is close to $\nu/2$ at $\delta=0.5$ but lies below it at 
smaller $\delta$ ($0.37$ at $\delta=0.25$), which we attribute to the short window $0\le tJ\le5$; the step is therefore a 
finite-window crossover that reaches the quantized value only for sufficiently large $\delta$. The errors are statistical: 
calibration drift is not included, and all points come from one chain of one device.

With interactions ($V=2J$) the circuits are deeper and noisier, and the raw data lose part of the plateau. 
Post-selection restores it and the trivial side stays at zero [Fig.~\ref{fig:hw}(b)]. Between $V=0$ and $2J$ the exact 
signal at $\delta=0.5$ changes only from $0.50$ to $0.48$, less than the hardware uncertainty, so these data show that the 
circuit and the noise correction work with interactions but do not by themselves resolve the effect of the interaction on 
the plateau. One point, at $\delta=1$, lies three standard errors from the exact value, which is not improbable among 
about twenty points, and the errors do not include calibration drift.

\begin{figure}[t]
\includegraphics[width=\columnwidth]{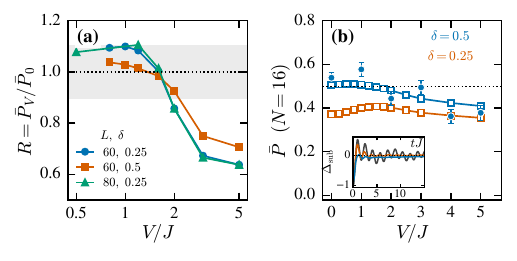}
\caption{Dependence of the bulk signal on the interaction. (a) Long chains, continuous time: ratio $R=\bar P_V/\bar P_0$ of the interacting and free running averages at the end of the admissible window $t=0.75\,t^*$, where $t^*$ is the time at which the front reaches the chain ends (vectorized TEBD, $\chi=256$; legend: chain length $L$ and dimerization $\delta$). Shaded: $R=1.0\pm0.1$. (b) 16 qubits, Floquet circuit: $\bar P$ ($0\le tJ\le5$) against $V$ for $\delta=0.5$ (blue) and $0.25$ (orange); TEBD of the circuit (squares) and, for $\delta=0.5$, \texttt{ibm\_kingston} data post-selected on the particle number (filled circles; error bars: standard error over 144 random bitstrings, calibration drift not included). Dotted: $\nu/2$. Inset: origin of the reduction at large $V$, the imbalance $\Delta_{\rm sub}=(N_{\rm odd}-N_{\rm even})/Q_{\rm exc}$ of the injected charge between the two sublattices against $tJ$ ($L=60$, $\delta=0.25$). The free particle keeps a coherent imbalance (grey: $V=0$); at $V=2J$ (orange) and $5J$ (blue) it relaxes to zero within a few inverse hoppings.}
\label{fig:V}
\end{figure}

\emph{Interactions.---}With $V\neq0$ the injected particle scatters off the density fluctuations of a maximally disordered 
background, and interactions of the order of the hopping are not a weak perturbation. To follow the continuous-time 
dynamics on long chains we evolve the density matrix itself with tensor networks: the state is vectorized into a chain 
with local dimension four and evolved by time-evolving block decimation (TEBD)~\cite{zwolak2004mixed,Verstraete2004,
schollwock2011density,paeckel2019time,itensor}. With bond dimensions $\chi=256$--$512$ the local densities are converged 
on chains of $L=60$--$100$ sites. We checked the results against bond dimension, time step and Trotter order, and against 
exact dynamical-typicality simulations of $L= 20$ chains~\cite{SM}. The exact benchmark is limited to $L=20$ and, in the bulk, to $V\le1.2J$; the larger interactions are checked only against the bond dimension.

In the bulk we compare each interacting evolution with the free evolution of the same chain through the ratio $R=\bar P_V/\bar P_0$ of running averages, which would decrease steadily in the presence of a dephasing rate. We find $R=1.0\pm0.1$ for $V$ up to $1.6J$ at $\delta=0.25$ and up to $2J$ at $\delta=0.5$, on chains of 60 and 80 sites [Fig.~\ref{fig:V}(a)].
For $V\gtrsim2J$ the signal is reduced, to $R=0.64$ at $V=5J$. This is not a slow decay: the reduction is established within a few inverse hoppings, when the interaction equalizes the weight of the particle on the two sublattices [inset of Fig.~\ref{fig:V}(b)].
The 16-qubit circuit behaves the same way on its shorter time window: $\bar P$ at $\delta=0.5$ changes from $\sim 0.50$ to $\sim 0.48$ between $V=0$ and $2J$, and the post-selected hardware values for $\delta=0.5$ lie within $0.1$ of the circuit simulation for $V$ from $0$ to $5J$ [Fig.~\ref{fig:V}(b), see also Ref.~\cite{SM}].
The transport of the injected charge confirms that interactions act slowly at small dimerization: at $V=0.5J$ it is ballistic at $\delta=0$, where the model is the integrable XXZ chain~\cite{prosen2013families,Ljubotina2019}, super-diffusive for $\delta=0.2$--$0.5$, and approaches diffusion only for $\delta\gtrsim0.7$~\cite{Znidaric2011,ljubotina2017spin,ilievski2018superdiffusion,bertini2021finite}.

\emph{What the signal means at $V\neq0$.---} The interaction in Eq.~\eqref{eq:H} breaks the sublattice symmetry that pairs $E$ and $-E$, but it keeps particle-hole and time-reversal symmetry, whose product is the chiral symmetry used for interacting chains. An 
integer winding number is then defined for the ground state through the zero-frequency single-particle Green function~\cite{gurarie2011single,manmana2012topological}. It is not an infinite-temperature quantity, and we know of no result that ties the 
infinite-temperature chiral displacement to it. At $V=0$ the chiral displacement equals $\nu/2$ exactly. At $V\neq0$ it is no longer 
quantized: it stays within a few percents of the free value up to $V\approx1.6$--$2J$ and then falls smoothly as $J$ increases. We 
therefore read the bulk signal at $V\neq0$ as a quantity that is stable near $\nu/2$, not as a measurement of an interacting invariant. 

\begin{figure}[t]
\includegraphics[width=\columnwidth]{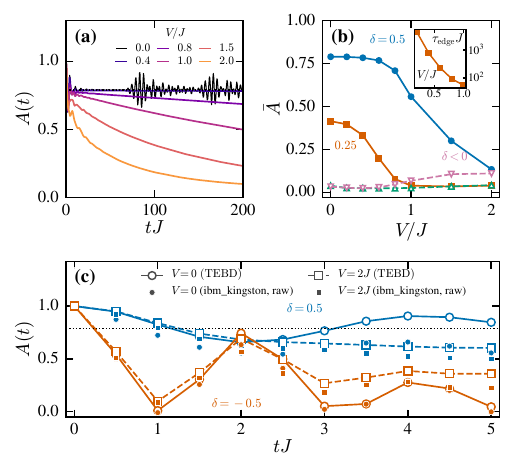}
\caption{Edge memory (injection at the chain end). (a), (b): $L=40$, vectorized TEBD, $\chi=256$. (a) $A(t)=2[N_1(t)-\frac12]$ at $\delta=0.5$ for several $V$ (legend, in units of $J$). Dotted: the free plateau $(1-r^2)^2\simeq0.79$. (b) 
Late-time memory $\bar A$, averaged over $tJ=100$--$200$, against $V$ for the topological chains $\delta=0.5$ and $0.25$ 
(filled) and the trivial chains $\delta=-0.25$, $-0.5$ (open, dashed). Inset: memory lifetime $\tau_{\rm edge}$ at 
$\delta=0.25$ against $V/J$, from the decay of $A(t)$. (c) $A(t)$ on the 16-qubit Floquet circuit ($dt=0.5$) for a 
topological ($\delta=0.5$, blue) and a trivial ($\delta=-0.5$, orange) chain at $V=0$ (solid lines, open circles) and 
$V=2J$ (dashed lines, open squares). Open symbols: TEBD of the circuit. Filled symbols: \texttt{ibm\_kingston}, raw data (circles: $V=0$, squares: $V=2J$); error bars (mostly smaller than the symbols): standard error over 80 random bitstrings.}
\label{fig:edge}
\end{figure}

\emph{Edge memory.---}The edge readout shows the topology most directly (Fig.~\ref{fig:edge}). A particle placed at the 
end of a topological chain partly stays there, bound to the end mode; in a trivial chain it leaves completely. The 
processor shows this contrast directly [Fig.~\ref{fig:edge}(c)]. With the particle injected at the first qubit, that qubit 
keeps on average $\bar A\approx 0.64$ in the topological chain and $0.24$ in the trivial one over $0.5\le tJ\le5$, against 
the exact $0.81$ and $0.28$. An interaction $V=2J$ reduces the contrast without removing it, and the hardware gives $0.
63$ against $0.30$ (exact $0.70$ and $0.39$).  The long-time memory of Fig.~\ref{fig:edge}(a,b) comes from tensor networks analysis. 
The deviations grow slowly with time, as noise drives the end qubit towards its infinite-temperature value $A=0$; 
post-selection on the particle number removes at least half of them~\cite{SM}.
Interactions eventually erase this memory, but slowly. For a well-dimerized chain ($\delta=0.5$) and $V$ up to about $0.6J$ the signal is practically unchanged over the longest times we reach, hundreds of inverse hoppings. For weaker 
dimerization the memory fades sooner, and its lifetime grows steeply as the interaction is reduced: halving $V$ makes it 
last almost ten times longer [inset of Fig.~\ref{fig:edge}(b)]. These lifetimes come from exponential fits to a 
single chain length, $L=40$; for the weakest interactions they exceed the simulated time and are extrapolated.

A heuristic picture is that the end mode sits at zero energy, in the middle of the gap, at a distance $2\delta$ from the 
bands, and a weak interaction cannot easily couple it to them. The memory would then be lost when $V$ becomes comparable 
to $2\delta$, and the data are consistent with this rule for the two dimerizations we studied [Fig.~\ref{fig:edge}(b)]. We 
have not derived a decay rate, and at infinite temperature the many-body spectrum has no gap, so we offer this only as a 
rule of thumb. This is reminiscent of the long edge coherence of strong zero modes~\cite{fendley2016strong,kemp2017long,else2017prethermal,bahri2015localization,parker2019topologically,kemp2020symmetry,jin2025topological}; here the memory is carried by a single-particle end mode, and its origin at infinite temperature is not settled by our simulations.
For strong interactions, $V\gtrsim J$, a trivial chain also keeps a small edge signal~\cite{SM}, so the contrast between the phases is clearest for $V\lesssim J$.

\emph{Anomalous Floquet phase.---}A Floquet walk can host topological phases that no static Hamiltonian has. For time 
steps beyond $J\,dt=\pi/2$ the gap at quasienergy $\pi/dt$ closes and reopens, and a second winding number $\nu_\pi$ 
appears next to $\nu_0$~\cite{kitagawa2010exploring,asboth2013bulk}. In these anomalous phases the winding $\nu_0$ alone 
does not predict the edge: a chain with $\nu_0=0$ can still bind a particle at quasienergy $\pi/dt$, and the bulk-boundary correspondence needs both windings. All runs above use a small time step, $J\,dt<\pi/2$, where $\nu_\pi=0$ and the walk has 
the winding of the Hamiltonian itself. The chiral displacement is a natural probe of the anomalous phases, because it is 
sensitive to both windings: measured with the two cyclic orderings of the circuit layers, its sum gives $\nu_0$ and its 
difference gives $\nu_\pi$~\cite{asboth2014chiral,SM}, while one ordering alone cannot always tell the phases apart. We 
therefore ran the circuit at a larger time step, without interactions, for dimerizations that cross all four phases of the 
Floquet phase diagram, and measured both orderings with the same infinite-temperature protocol. 
The $\pi$-gap signal is of order one in both anomalous phases and drops towards the trivial phases, and the zero-gap 
signal tells the two anomalous phases apart. The measured values follow the exact curves of the same 16-site chain. Most 
of their distance from integers is already present in the exact curves, a finite-size and short-time effect; The run has 
limits: it covers five steps on 16 sites; and at this time step the trivial phases are sampled only close to the 
transition lines and at the dimer limits. 
Details are in the Supplemental Material~\cite{SM}.

\emph{Discussion.---}
For free fermions, one local measurement on an infinitely hot chain, followed by time evolution, reveals the winding 
number of the Hamiltonian: the bulk chiral displacement gives it, and the edge return probability gives the weight of the 
topological end mode, both exactly only at infinite temperature. With interactions the bulk signal stays within a few 
percent of its free value up to $V\approx1.6$--$2J$ but is no longer quantized, and in tensor-network simulations the edge 
memory of a well-dimerized chain persists for hundreds of inverse hoppings for $V$ up to about $0.6J$.

Because the initial state is a uniform mixture of bitstrings, the protocol fits current quantum processors~\cite{preskill2018quantum} without any state preparation, 
and a 16-qubit device already resolves the difference between topological and trivial chains in both readouts, with and 
without interactions, although it does not resolve the effect of the interaction within its errors. Two limits of the 
present demonstration are that 16 qubits can be simulated exactly, and that the measured values are the exact bitstring 
average up to a measured noise correction. Turning the time evolution into a Floquet walk costs little at small time step, 
because the background is invariant under any drive and heating of the injected particle is expected to be slow there.

The same idea applies to other symmetry classes and to quantum simulators with local density readout~\cite{Cheneau2012,rosenberg2024dynamics,Meier.2016}. Natural next steps are larger processors, a direct estimate of the signal without the exact reference, longer hardware runs that reach the slow loss of the edge memory under interactions, the anomalous Floquet regime at longer times and with interactions, and a theory of the edge lifetime, including the dephasing rate of the bulk signal at long times~\cite{young2025}.

\begin{acknowledgments}
This work received financial support from CNCS/CCCDI-UEFISCDI, under projects number PN-IV-P1-PCE-2023-0159 and PN-IV-P1-PCE-2023-0987
and by the National Research, Development and Innovation Office - NKFIH Project No. K142179.
We acknowledge the Digital Government Development and Project Management Ltd.~for awarding us access to the Komondor HPC facility based in Hungary, and the computing infrastructure of the University of Oradea and IOSIN-PACTES at the Institute of Space Science -- INFLPR Subsidiary, Bucharest-M\u{a}gurele, Romania. We acknowledge the use of IBM Quantum services for this work.
\end{acknowledgments}


\bibliography{references}

\clearpage
\onecolumngrid
\begin{center}
{\large\bf Supplemental Material for ``Reading out topology from an infinitely hot chain''}\\[4pt]
C.~P.~Moca, B.~Ostahie, and B.~D\'ora
\end{center}
\vspace{6pt}
\twocolumngrid
\setcounter{equation}{0}\setcounter{figure}{0}\setcounter{table}{0}\setcounter{section}{0}
\renewcommand{\theequation}{S\arabic{equation}}
\renewcommand{\thefigure}{S\arabic{figure}}
\renewcommand{\thetable}{S\arabic{table}}
\renewcommand{\thesection}{S\arabic{section}}

\section{Injection at infinite temperature}\label{sm:inj}

Measuring site $j_0$ of the infinitely hot chain and finding it occupied turns $\rho_\infty=2^{-N}\mathbb 1$ into
\begin{equation}
\rho_0=\frac{n_{j_0}\rho_\infty n_{j_0}}{\mathrm{Tr}(n_{j_0}\rho_\infty)}=2\,n_{j_0}\rho_\infty ,
\end{equation}
the uniform mixture of all occupation patterns with site $j_0$ filled. Because $\rho_\infty$ is stationary under any Hamiltonian, the density at later times is a correlation function of the hot chain,
\begin{equation}
N_x(t)=\tfrac12+2\langle\delta n_{j_0}(0)\,\delta n_x(t)\rangle_\infty ,
\label{eq:Sinj}
\end{equation}
with $\delta n=n-\tfrac12$. The excess charge $\sum_x(N_x-\tfrac12)=\tfrac12$ is conserved: the measurement injects half a particle into a featureless background, with or without interactions.

For $V=0$ the excess moves as half of a single particle that starts on site $j_0$,
\begin{equation}
N_x(t)-\tfrac12=\tfrac12\,|U_{xj_0}(t)|^2 ,
\label{eq:Sfree}
\end{equation}
where $U=e^{-iht}$ is the single-particle propagator. The many-body problem reduces to a single-particle 
quantum walk. In the bulk, Eq.~(2) of the main text then gives half of the single-particle mean chiral 
displacement, whose time average is the winding number~\cite{Cardano.2017,maffei2018topological}, so $\bar P=\nu/2$. Using the site index instead of the cell coordinate only shifts $P$ by the constant $-\tfrac14$ and leaves the contrast between the phases unchanged. At the chain end, $A(t)=|U_{11}(t)|^2$ approaches the weight of the end mode on the first site squared, $A(\infty)=(1-r^2)^2$ with $r=(1-\delta)/(1+\delta)$, in the topological chain and zero in the trivial one.

\section{Finite temperature}\label{sm:thermal}

\begin{figure}[t]
\includegraphics[width=\columnwidth]{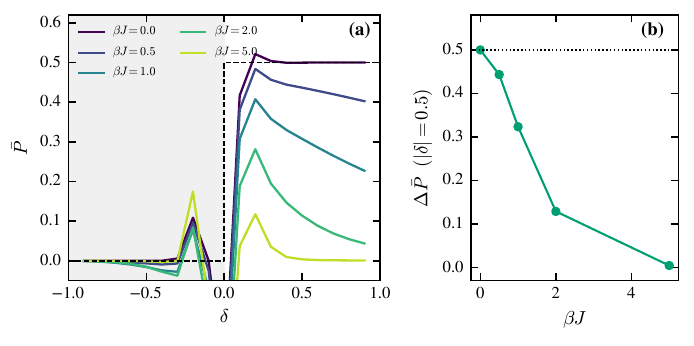}
\caption{Finite temperature, free chain ($L=240$, injection at the centre, average over $tJ=30$--$80$). (a) $\bar P(\delta)$ for several inverse temperatures; dashed: $\nu/2$. Near $\delta=0$ the average is not converged because the correlation length exceeds the distance travelled. (b) Contrast $\Delta\bar P=\bar P(\delta=0.5)-\bar P(\delta=-0.5)$; dotted: $1/2$.}
\label{fig:Sthermal}
\end{figure}

To see whether the quantization is special to $T=\infty$, we start instead from the thermal state of the 
free chain and condition on the same measurement outcome. The excess is then still computed exactly, from 
the single-particle correlation matrix. At $\beta=0$ the plateau $\nu/2$ is recovered (Fig.~\ref
{fig:Sthermal}). At lower temperature the measurement also removes the thermal correlations between site 
$j_0$ and its neighbours, the injected charge no longer populates all single-particle states equally, and the topological plateau shrinks: the contrast between $\delta=\pm0.5$ falls from $0.50$ at $\beta=0$ to 
almost zero at $\beta J=5$. The readout is exact only at infinite temperature. 

\section{Floquet chiral walk}\label{sm:floquet}

\begin{figure*}[t]
\includegraphics[width=\textwidth]{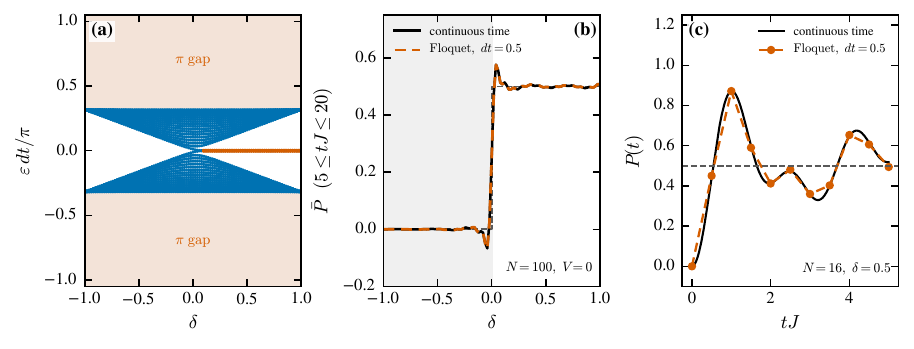}
\caption{Floquet chiral walk ($V=0$, $dt=0.5$). (a) Quasienergies of $U_F$ for an open chain of $N=40$ sites, in units of $\pi/dt$. The spectrum stays within $|\varepsilon|dt\le1$, so the $\pi$ gap (shaded) is wide open; orange: zero-quasienergy end states, present only for $\delta>0$. (b) Time-averaged MCD of a particle injected at the centre of an $N=100$ chain ($5\le tJ\le20$): Floquet walk and continuous-time evolution coincide and approach $\nu/2$ (dashed). (c) $P(t)$ at $\delta=0.5$, $N=16$: the Floquet walk sampled at $t=k\,dt$ (dots) and the continuous-time evolution (line).}
\label{fig:Sfloquet}
\end{figure*}

\begin{figure*}[t]
\includegraphics[width=\textwidth]{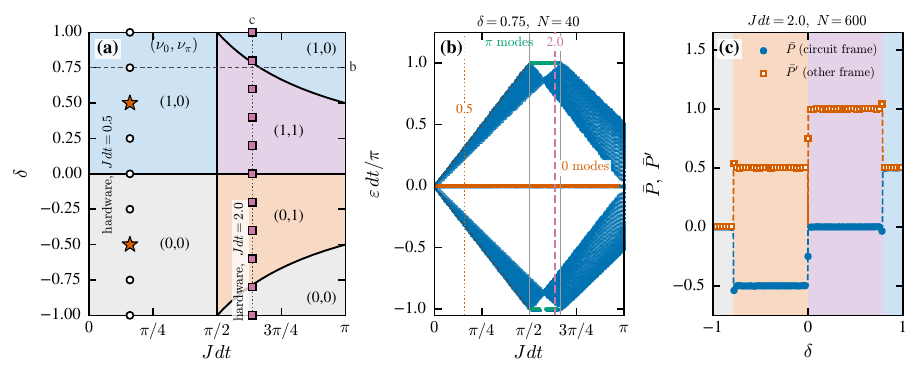}
\caption{Phase diagram of the free Floquet walk. (a) Winding numbers $(\nu_0,\nu_\pi)$ in the plane of time step $J\,dt$ and dimerization $\delta$, 
computed from the Bloch operators of the circuit frame and of the other frame (colours: $(0,0)$ grey, $(1,0)$ blue, $(0,1)$ orange, $(1,1)$ purple; $\nu_\pi$ is taken non-negative). Black lines: the exact gap closings $J\,dt=\pi/2$, $\delta=0$ and $|\delta|=\pi/(2J\,dt)$. The hardware runs of the main 
text have $J\,dt=0.5$: open circles, the dimerizations $\delta=-1,-0.75,\dots,1$ of the bulk scan of Fig.~2 (at $V=0$ and $2J$); stars, the chains $\delta=\pm0.5$ of the time traces and edge runs of Figs.~1(c) and 4(c). Squares: the additional run at $V=0$ and $J\,dt=2.0$, $\delta=-1,-0.8,\dots,1$ 
(Fig.~\ref{fig:Swalk}); the squares at $\delta=\pm0.8$ lie only $0.015$ outside the lines $|\delta|=\pi/4\approx0.785$. The dashed horizontal line (label b) is the cut of panel (b), $\delta=0.75$, and the dotted vertical line (label c) is the cut of panel (c), $J\,dt=2.0$. (b) Quasienergies $\varepsilon\,dt/\pi$ of the circuit-frame Floquet operator of an open chain of $N=40$ sites along $\delta=0.75$, against $J\,dt$. Blue: all states; orange: zero modes ($|\varepsilon|\,dt<2\times10^{-3}\pi$); green: end modes at $\pm\pi/dt$ (same tolerance). Grey vertical lines: $J\,dt=\pi/2$, where the $\pi$ gap closes at $k=0$, and $J\,dt=2\pi/3$, where it closes at $k=\pi$ for this $\delta$; the $\pi$ end modes exist between them, the zero modes for all $J\,dt$. Grey 
dashed lines: the band edge $|\varepsilon|\,dt=2J\,dt$, valid up to $J\,dt=\pi/2$. The vertical dotted orange line marks the hardware time step $J\,dt=0.5$ and the vertical dashed pink line the time step $J\,dt=2.0$ of the squares in (a); the latter lies inside the window of the $\pi$ end modes. (c) 
Long-time mean chiral displacement along $J\,dt=2.0$ for an open chain of $N=600$ sites, injection at the centre, average over Floquet steps 20 to 120, $\delta=-0.99,-0.96,\dots,0.99$, in the circuit frame $U_F$ ($\bar P$, filled circles) and in the other frame $U_F'$ ($\bar P'$, open squares). About two 
sites per step bound the front, so it stays inside the chain. Dashed: $(\nu_0\mp\nu_\pi)/2$ from the winding numbers; background colours as in (a), with 
boundaries at $\delta=-\pi/4$, $0$ and $\pi/4$. The points closest to a boundary deviate because the gap is small there.}
\label{fig:Sphase}
\end{figure*}

\begin{figure*}[t]
\includegraphics[width=\textwidth]{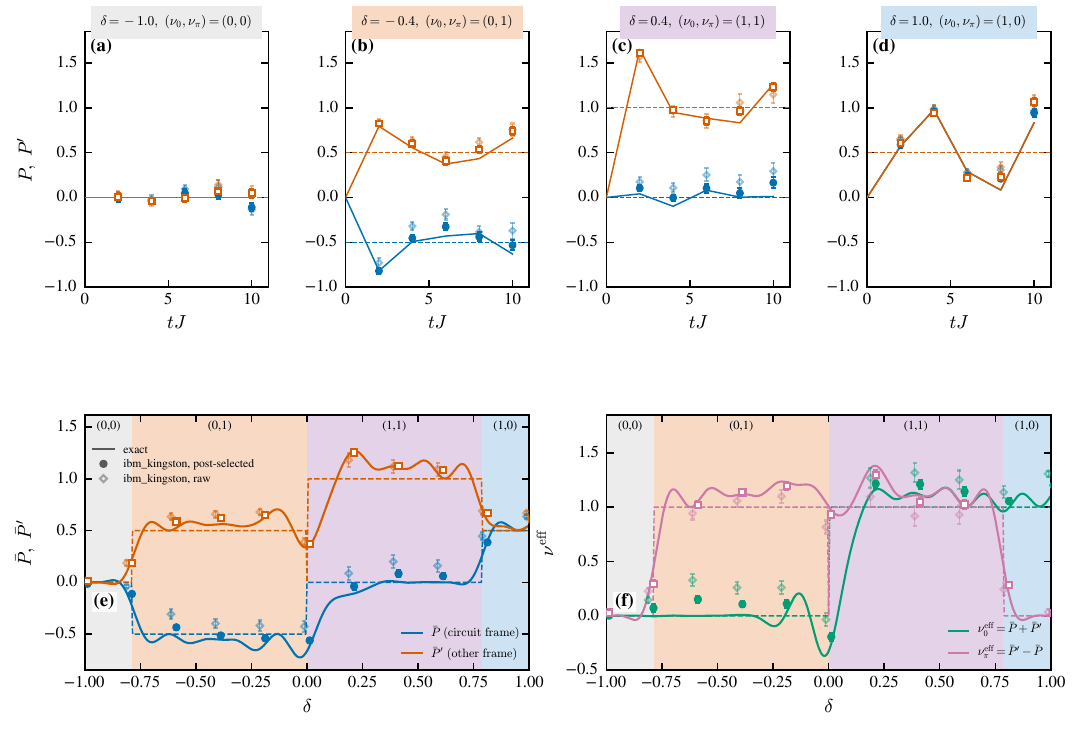}
\caption{Readout of the Floquet walk at $J\,dt=2$ ($V=0$, $N=16$ sites, injection at site $8$: the chain of the processor): exact curves and \texttt{ibm\_kingston} data (see the section on hardware runs). (a)--(d) Chiral displacement in the circuit frame, $P(t)$ (blue), and in the other frame, $P'(t)$ (orange), at one dimerization in each phase of Fig.~\ref{fig:Sphase}(a): $\delta=-1,-0.4,0.4,1$ (the outer two are dimer limits). Lines: exact. Symbols: \texttt{ibm\_kingston} data, post-selected (filled circles for $P$, open squares for $P'$) and raw (light diamonds), with statistical errors. Dashed: the plateaus $(\nu_0\mp\nu_\pi)/2$. (e) Time averages $\bar P$ and $\bar P'$ over the first five steps against $\delta$; line: exact; symbols: \texttt{ibm\_kingston} data. (f) The effective numbers $\nu_0^{\rm eff}=\bar P+\bar P'$ and $\nu_\pi^{\rm eff}=\bar P'-\bar P$, same window and data; dashed: $\nu_0$ and $\nu_\pi$. Background colours and phase labels as in Fig.~\ref{fig:Sphase}(a).}
\label{fig:Swalk}
\end{figure*}
Under the Jordan--Wigner mapping each bond becomes a two-qubit gate, $R_{XX}R_{YY}R_{ZZ}$, and bonds of the same type commute. This gives the brickwork 
circuit of Fig.~1(b) and the Floquet step $U_F=e^{-ih_Adt/2}e^{-ih_Bdt}e^{-ih_Adt/2}$. The symmetric splitting keeps the chiral symmetry, $\Gamma U_F\Gamma=U_F^\dagger$, so the walk is characterized by the winding numbers $\nu_0$ and $\nu_\pi$ of its gaps at quasienergy $0$ and $\pi/dt$~\cite{kitagawa2010exploring,asboth2013bulk}, and its mean chiral displacement measures a combination of the two, given below~\cite{Cardano.2017}. Since all 
single-particle quasienergies obey $|\varepsilon|dt\le(\|h_A\|+\|h_B\|)dt=2Jdt=1<\pi$, the $\pi$ gap never closes, $\nu_\pi=0$, and the walk has the 
winding number of $H$ (the phase diagram below shows how far $dt=0.5$ is from the first closing). Figure~\ref{fig:Sfloquet} confirms this: zero-quasienergy end states exist only for $\delta>0$, and the time-averaged displacement of the walk coincides with that of the continuous-time evolution.

The quasienergies of a Floquet walk live on a circle, $\varepsilon\,dt\in(-\pi,\pi]$, and chiral symmetry singles out the two points $0$ and $\pi$, around 
which the spectrum can have a gap. Each gap has its own winding number, $\nu_0$ and $\nu_\pi$, and its own end modes, $U_F\phi=+\phi$ and $U_F\phi=-\phi$. 
The two windings follow from the Bloch form of $U_F$ and of the walk in the second symmetric frame, $U_F'=e^{-ih_Bdt/2}e^{-ih_Adt}e^{-ih_Bdt/2}$ (the same 
gates in a different order of the layers). We call $U_F$, the period of the main text that is realized on the processor, the circuit frame, and $U_F'$ the 
other frame; the two are related by a cyclic shift of the gate sequence, $U_F'=W U_F W^{-1}$ with $W=e^{-ih_Bdt/2}e^{-ih_Adt/2}$, and have the same 
quasienergies and end modes. They differ in the stroboscopic times at which the density is read. If $\nu$ and $\nu'$ are the winding numbers of the 
off-diagonal element of the two Bloch operators, then $\nu_0=(\nu+\nu')/2$ and $\nu_\pi=(\nu-\nu')/2$~\cite{asboth2014chiral}. The mean chiral 
displacement of a particle injected in the bulk is then $\bar P=(\nu_0-\nu_\pi)/2$ in the circuit frame and $\bar P'=(\nu_0+\nu_\pi)/2$ in the other frame. One frame alone cannot tell $(\nu_0,\nu_\pi)=(1,1)$ from $(0,0)$; the two frames together can.

The phase boundaries are exact (Fig.~\ref{fig:Sphase}). At $k=0$ both layers of the Bloch Hamiltonian are 
proportional to $\sigma_x$ and commute, so the quasienergies are $\pm2J\,dt$ for every $\delta$, and the 
$\pi$ gap closes when $2J\,dt=\pi$. At $k=\pi$ they are $\pm2\delta J\,dt$: the $0$ gap closes at 
$\delta=0$, and the $\pi$ gap at $2|\delta|J\,dt=\pi$. For $0<J\,dt<\pi$ these are the three black lines 
of Fig.~\ref{fig:Sphase}(a). Below $J\,dt=\pi/2$ the diagram is that of the static chain, $(\nu_0,\nu_\pi)=(1,0)$ for $\delta>0$ and $(0,0)$ for $\delta<0$. Above it the walk has anomalous phases, $(1,1)$ for $0<\delta<\pi/(2J\,dt)$ and $(0,1)$ for $-\pi/(2J\,dt)<\delta<0$, which have no static counterpart; in 
the $(0,1)$ phase the chain has end modes at quasienergy $\pi/dt$ although $\nu_0=0$. Outside the 
hyperbolas the phases are again $(1,0)$ and $(0,0)$. Panel (b) shows the quasienergies of an open chain 
along the dashed cut: the $\pi$ gap is empty at small $dt$, closes at $J\,dt=\pi/2$, and the end modes at $\pm\pi/dt$ (green) exist until the gap closes again at $J\,dt=\pi/(2\delta)$, while the zero modes 
(orange) are present throughout because $\nu_0=1$. The vertical lines in panel (b) mark the hardware time steps: $J\,dt=0.5$ (dotted) is far below the first closing, and $J\,dt=2.0$ (dashed) lies inside the window of the $\pi$ end modes at this $\delta$. Panel (c) is a real-space check along the dotted cut: the long-time displacements in the two frames sit on the plateaus $(\nu_0\mp\nu_\pi)/2$ (dashed lines).

Figure~\ref{fig:Swalk} shows what the readout looks like at $J\,dt=2$ on the 16 sites of the processor; the lines are the exact curves and the symbols the hardware data discussed in the section on hardware runs. In each phase the displacements in the two frames, $P(t)$ and $P'(t)$, oscillate around the plateaus $(\nu_0\mp\nu_\pi)/2$ [panels (a)--(d)]. At $\delta=-1$ the particle does not move and both traces vanish; at $\delta=1$ it oscillates inside its dimer and averages to about $1/2$ in both frames. Averaging over the first five steps, the window of the hardware run, gives $\bar P$ and $\bar P'$ [panel (e)], and from them the effective numbers $\nu_0^{\rm eff}=\bar P+\bar P'$ and $\nu_\pi^{\rm eff}=\bar P'-\bar P$ [panel (f)]. We call them effective because a chain of 16 sites and five steps does not give integers. The main reason is the finite size: near $\delta=0$ the wave packet reaches the ends of the chain after about four steps, and the signal then differs from that of a long chain, while at $\delta=0.6$ the two agree over all ten steps. In the two anomalous phases the exact $\nu_\pi^{\rm eff}$ is therefore between $1.0$ and $1.4$ and not exactly $1$. The hardware data are compared with the exact curves of the same chain and window.

 The circuits of the main text use $J\,dt=0.5$, far from the first line $J\,dt=\pi/2$ and in the static corner of the 
 diagram, where $\nu_\pi=0$ and $\bar P=\bar P'=\nu_0/2$. The bulk scan of Fig.~2 (open circles in Fig.~\ref{fig:Sphase}(a)) is a vertical cut at fixed $J\,dt$ that crosses the only transition line of this 
 region, $\delta=0$. The time traces of Fig.~1(c) and the edge runs of Fig.~4(c) (stars) are one chain on 
 each side of it, $\delta=\pm0.5$. These runs therefore do not test the anomalous phases; the separate run at $J\,dt=2.0$ (squares) does, and is described in the section on hardware runs. The diagram is exact for $V=0$. The runs at $V=2J$ use $J\,dt=0.5$ and the same $\delta$, and we have not mapped how the interaction moves the boundaries.

Heating, the usual obstacle for interacting Floquet systems, cannot change the background, which starts at infinite 
temperature and is invariant under any drive. The injected particle can still decay; heating of it is expected to be slow 
when $2\pi/dt$ is large compared with $J$ and $V$ (the interacting runs use $dt=0.5$, $2\pi/dt\approx12.6J$), and we have 
not tested the interacting circuit at larger $dt$.

\section{Hardware runs}\label{sm:hw}

\begin{figure*}[t]
\includegraphics[width=\textwidth]{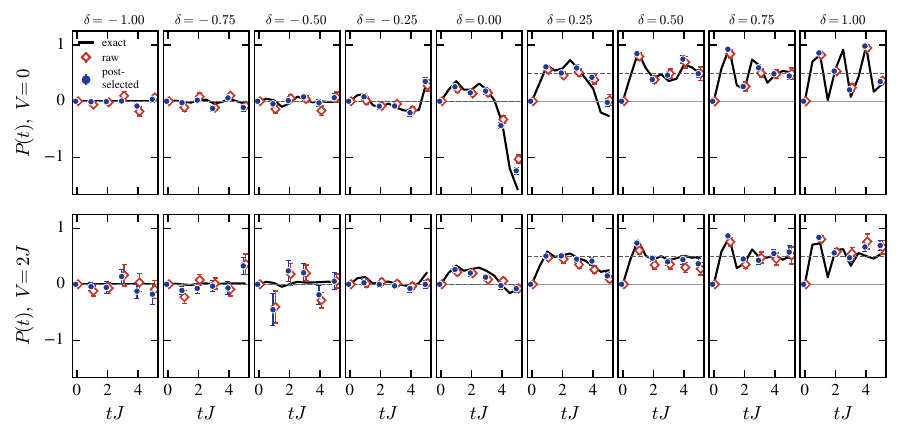}
\caption{All hardware time traces ($N=16$, injection at the centre); top: $V=0$, bottom: $V=2J$. Line: exact ensemble average of the circuit. Diamonds: raw data; circles: post-selected; both from Eq.~\eqref{eq:Sest}, with standard errors over the bitstrings. Dashed: $\nu/2$.}
\label{fig:Shw}
\end{figure*}

The circuits ran on a chain of 16 qubits of \texttt{ibm\_kingston}~\cite{javadiabhari2024quantum}. The runs described in this and the next two paragraphs have $J\,dt=0.5$; the run at $J\,dt=2.0$ is described at the end of this section. For every $\delta$ we used $144$ random bitstrings with the injected qubit set to one ($64$ at $V=2J$, $\delta\le-0.75$), each evolved for $2,4,\dots,10$ Floquet steps and measured in all qubits, so that every shot gives the full profile $n_x(t)$. For $\delta=\pm0.5$ at $V=0$ 
we measure both the even and odd steps, so that Fig.~1(c) shows ten times. The interaction scan of Fig.~3(b) at $\delta=0.5$ used the same chain of bitstrings. For the edge signal the particle was injected at the first qubit of the chain, with $80$ random bitstrings for each of $\delta=\pm0.5$ and $V=0$, $2J$, and all steps $1,\dots,10$.

A single bitstring carries a background of about eight particles that moves together with the injected half-particle. Averaging the raw data over a few hundred bitstrings would therefore leave a large sampling error that has nothing to do with the device. We sample only the effect of the noise,
\begin{equation}
P^{\rm hw}(t)=P^{\rm ex}(t)+\frac1M\sum_{b}\left[P_b^{\rm hw}(t)-P_b^{\rm ex}(t)\right],
\label{eq:Sest}
\end{equation}
where $P^{\rm ex}$ is the exact ensemble average (free walk at $V=0$, TEBD of the circuit at $V=2J$) and $P_b^{\rm hw}$, 
$P_b^{\rm ex}$ are the measured and noiseless values for bitstring $b$. Error bars are standard errors over the 
bitstrings. They do not include calibration drift, and every point comes from one chain of one device. The reference $P^{\rm ex}$ carries the signal: Eq.~\eqref{eq:Sest} is the bitstring average. We apply no error mitigation~\cite{temme2017mitigation,bravyi2021mitigating,kim2023evidence} other than discarding shots that violate particle-number conservation~\cite{endo2018practical,bonetmonroig2018low,chang2025probing}; about half of the shots survive.

Figure~\ref{fig:Shw} shows all time traces. At $V=0$ the hardware follows the exact walk at all times. At $V=2J$ the raw data drop below it at 
late times in the topological phase, and post-selection restores most of the signal. The largest deviation, at $\delta=1$, comes from the last 
two times. The same estimator, with $P$ replaced by $A$, gives the edge signal of Fig.~4(c). The raw data stay within $\sim 10\%$ of the exact 
values, except for the topological chain at $V=0$, where the deviation grows to $\sim 30\%$ at $tJ=5$, and post-selection halves them; the contrast 
keeps $75\%$ of its exact value at $V=0$ and all of it at $V=2J$.

One further run explores the anomalous phases of Fig.~\ref{fig:Sphase}. It uses $J\,dt=2.0$ and $V=0$ on the same 16 qubits, with the particle injected at the centre. For eleven values of the dimerization, $\delta=-1,-0.8,\dots,1$, and for both frames, the circuit of Fig.~1(b) and the circuit with the layers in the other order, we ran the same $144$ random bitstrings as in the scan of Fig.~2, with $500$ shots per circuit and the steps $1,\dots,5$. The analysis is the same as above, Eq.~\eqref{eq:Sest}, with the exact free walk as reference and post-selection on the particle number; between $59\%$ and $75\%$ of the shots survive.

Figure~\ref{fig:Swalk} shows the result: the symbols are the hardware data and the lines the exact curves of the same 
chain. The hardware follows the exact traces for the five steps [panels (a)--(d)]. The averages $\bar P$ and $\bar P'$ lie 
slightly above the exact values at most values of $\delta$ [panel (e)]. The two shifts have the same sign, so they add in 
$\nu_0^{\rm eff}$ and largely cancel in $\nu_\pi^{\rm eff}$ [panel (f)]. As a result $\nu_\pi^{\rm eff}$ agrees with the 
exact value to within $0.08$ at all eleven values of $\delta$, with a statistical error of about $0.03$. It is of order 
one in both anomalous phases (between $0.9$ and $1.3$ for $|\delta|\le0.6$), drops to about $0.3$ at $\delta=\pm0.8$, and 
vanishes in the dimer limits $\delta=\pm1$. The points at $\delta=\pm0.8$ lie only $0.015$ from the transition lines, so 
they test the drop of $\nu_\pi^{\rm eff}$ towards the trivial phases but not the position of the boundary.

\begin{figure*}[t]
\includegraphics[width=\textwidth]{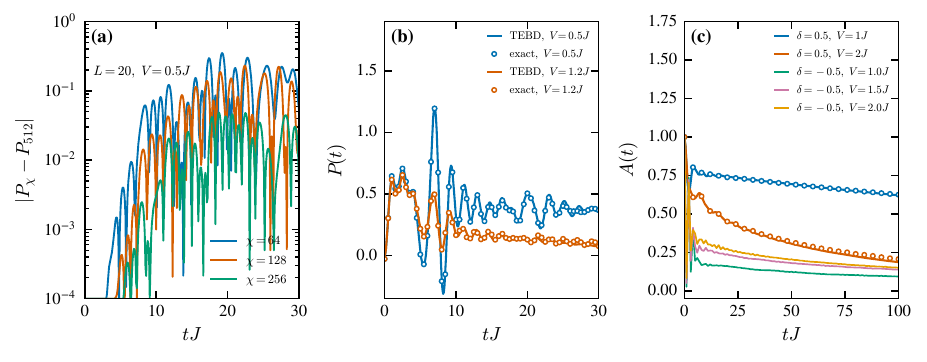}
\caption{Numerical accuracy at $L=20$. (a) Deviation of $P(t)$ from the $\chi=512$ result for smaller bond dimensions ($\delta=0.25$, $V=0.5J$). (b) $P(t)$ from TEBD with $\chi=512$ (lines) and from exact dynamical typicality (circles) for $\delta=0.25$, $V=0.5J$ and $1.2J$. (c) Edge signal $A(t)$: TEBD with $\chi=256$ (lines) and exact typicality (circles) for $\delta=0.5$; exact typicality for the trivial chain $\delta=-0.5$ at $V=1$, $1.5$, $2J$ (thin lines), which shows the residual signal discussed in the text.}
\label{fig:Sacc}
\end{figure*}
\begin{figure*}[t]
\includegraphics[width=\textwidth]{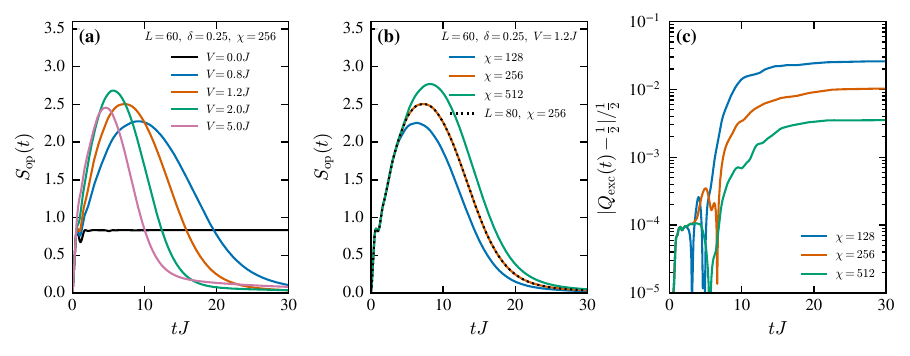}
\caption{Entanglement of the vectorized density matrix at the central bond (bulk injection, $\delta=0.25$). (a) $S_{\rm op}(t)$ for $L=60$, $\chi=256$ and several $V$; at $V=0$ (black) it saturates at a low value. (b) Dependence on the bond dimension at $V=1.2J$ ($L=60$), and the same run for $L=80$ (dotted). The maximum grows with $\chi$ and the late-time decrease slows down: both are set by the truncation. (c) Relative drift of the excess charge $Q_{\rm exc}$, which is exactly $\tfrac12$ in the exact dynamics, for the runs of panel (b).}
\label{fig:Sent}
\end{figure*}
The effective number $\nu_0^{\rm eff}$ separates the two anomalous phases: it is about $0.1$ for $\delta<0$ and about $1.
2$ for $\delta>0$ (exact: about $0$ and $1.1$). It lies above the exact value by $0.07$ to $0.15$ at all $\delta$ except 
$-1$, an offset whose origin we have not traced. Post-selection reduces the largest deviations by a factor of two to 
three. The run has no interaction and probes five steps on 16 sites, so it measures the effective numbers of this chain 
and window and not the integer windings. At $J\,dt=2$ the trivial phases occupy $|\delta|>\pi/4$, so the 
run samples them only at $\delta=\pm0.8$, which lie $0.015$ from the lines (where $\nu_\pi^{\rm eff}$ is still $0.3$), and 
at the dimer limits $\delta=\pm1$, where the particle is frozen or confined to a dimer.

\section{Interactions and the winding number}\label{sm:chiral}

The interaction $V\sum_j(n_j-\tfrac12)(n_{j+1}-\tfrac12)$ is, under the Jordan--Wigner mapping, a $ZZ$ term. It 
anticommutes with the sublattice parity $S=\prod_{j\ \rm even}Z_j$ that maps $H\to-H$, so it breaks the unitary chiral 
symmetry of the free chain. It commutes with the particle-hole transformation $\mathcal C=\prod_jX_j$ and with complex 
conjugation $K$ (time reversal in the density basis), hence with their product $K\mathcal C$. 
The product $K\mathcal C$ is the chiral symmetry that was used for 
interacting chains~\cite{gurarie2011single,manmana2012topological}: for the ground state, the zero-frequency 
single-particle Green function then has an integer winding, with a bulk-boundary correspondence. 

The infinite-temperature chiral displacement is a density-density observable, and we know of no result that ties it to 
this ground-state invariant. At $V=0$ it equals $\nu/2$ exactly; at $V\neq0$ the data of Fig.~3 show that it is not 
quantized.

\section{Tensor-network simulations}\label{sm:tn}

We evolve the density matrix itself, in vectorized form~\cite{Verstraete2004,zwolak2004mixed}, with TEBD~\cite{Vidal_2004,schollwock2011density,paeckel2019time} in ITensor~\cite{itensor} and particle-number conservation. The initial state $2n_{j_0}\rho_\infty$ is a product state. For the 16-qubit circuit TEBD applies the gates of $U_F$ themselves. On long chains, bulk averages are taken before the injected charge reaches the chain ends~\cite{Rossi_2022}.

The densities we use are converged: on chains with $L\ge60$ the ratio $R=\bar P_V/\bar P_0$ changes by at most $0.02$ between bond dimensions $128$ and $512$, and on $L=20$ the results agree with an exact evaluation of Eq.~\eqref{eq:Sinj} by dynamical typicality~\cite{bartsch2009dynamical}, for both the bulk and the edge signal (Fig.~\ref{fig:Sacc}). The bulk benchmark of Fig.~\ref{fig:Sacc}(b) covers $V=0.5J$ and $1.2J$ at $\delta=0.25$; the results at larger $V$, including $R=0.64$ at $V=5J$, are checked only against the bond dimension. Short chains at small bond dimension show a spurious decay of $P(t)$ [Fig.~\ref{fig:Sacc}(a)], so they cannot be used to extract a dephasing time. The exact simulation also reproduces the small edge signal of the trivial chain at $V\gtrsim J$ [Fig.~\ref{fig:Sacc}(c)], which is therefore not a numerical artifact.

The edge lifetime $\tau_{\rm edge}$ of Fig.~4 is obtained from an exponential fit to the time-averaged $A(t)$ at $L=40$; for the weakest interactions it exceeds the simulated time and is an extrapolation. The fit is made for $L=40$ only.  The spreading exponent $\alpha=d\ln\langle x^2\rangle/d\ln t$ of the injected charge at $V=0.5J$ is $\alpha\approx1.9$ at $\delta=0$, $1.4$--$1.7$ for $\delta=0.2$--$0.5$, and $\alpha\approx1$ at $\delta=0.7$.

\section{Entanglement of the vectorized density matrix}\label{sm:ent}
Since $\rho(t)=2^{-L}[\mathbb 1+2\,\delta n_{j_0}(t)]$, the entanglement $S_{\rm op}$ of the vectorized state is the operator entanglement of the injected density: it measures how complex this operator becomes as it spreads (Fig.~\ref{fig:Sent}). In the free chain $\delta n_{j_0}(t)$ remains a fermion bilinear, and $S_{\rm op}$ saturates at a small value. With interactions the injected particle scatters off the background, and $S_{\rm op}$ grows quickly, peaks after $5$--$10$ inverse hoppings, and is not converged in the bond dimension. Its later decrease is a truncation effect, slower for larger bond dimension: the truncation removes first the longest operator strings. Discarding such strings is known to leave the transport of conserved densities nearly unchanged~\cite{rakovszky2022dissipation}, and this is what we find: the excess charge stays within $1\%$ of $\tfrac12$ up to $tJ=30$ at bond dimension $256$, and the densities agree with the exact results above. The tensor-network results are reliable for the densities used in this work, while the entanglement itself is not converged beyond its maximum.

\end{document}